\documentclass[preprint,12pt,a4paper]{elsarticle}
\usepackage[T1]{fontenc}
\usepackage[utf8]{inputenc}
\usepackage{lmodern}
\usepackage{amsmath}
\usepackage{booktabs}
\usepackage{array}
\usepackage{microtype}
\usepackage{enumitem}
\usepackage{xcolor}
\usepackage{adjustbox}
\usepackage[colorlinks=true,linkcolor=black,urlcolor=blue!50!black,citecolor=black]{hyperref}
\newcommand{\topicleak}{\mathrm{TopicLeak}}
\setlist{nosep,leftmargin=1.4em}

\journal{Journal of Information Security and Applications}

\begin{document}

\begin{frontmatter}

\title{Sensitivity Is Not a Topic: A Topic-Decorrelated Arabic--English Benchmark for Prompt Data-Leakage Guardrails and the Shortcut It Still Contains}

\author[moc]{Mustafa S. Aljumaily}
\ead{mustafasadiq0@gmail.com}
\author[uom]{Nawar S. Alseelawi\corref{cor1}}
\ead{nawar.alseelawi@uomisan.edu.iq}
\cortext[cor1]{Corresponding author.}

\affiliation[moc]{organization={Missan Oil Company (MOC)},
            city={Al Amarah},
            state={Maysan},
            country={Iraq}}
\affiliation[uom]{organization={University of Misan},
            city={Al Amarah},
            state={Maysan},
            country={Iraq}}

\begin{abstract}
Employees paste operational text into cloud language models, and the sensitivity of such text is a level assigned by the policy of the organization, not a data type that a pattern can match. This paper presents a benchmark of 4{,}600 synthetic prompts in Modern Standard Arabic, Iraqi dialect, Arabizi, mixed script and English. In this benchmark, every topic of a reference policy for an oil company appears at every sensitivity level, so the topic carries no information about the level ($\topicleak = 0.025$, the structural floor of the design). Two external annotators failed to agree on the benchmark (Cohen's $\kappa = 0.251$). Two expert authors agreed on the binary decision ($\kappa = 0.721$) but not on the four levels ($\kappa = 0.403$), and their adjudicated labels on 460 prompts are the reference. The results show that off-the-shelf PII tools do not separate the sensitive prompts from the non-sensitive ones (Presidio flags 85\% of the non-sensitive prompts). A local model of 7 billion parameters used as a judge reaches $F_1 = 0.752$ at 8.6\,s per prompt, while a linear classifier trained on the benchmark with the test topic held out reaches $F_1 = 0.896$ at 1.3\,ms. However, a one-line rule, ``the prompt contains a number'', reaches $F_1 = 0.779$. Thus, the benchmark removes the topic shortcut but still contains a number shortcut, which is measured and reported. Therefore, the classifier result holds on this benchmark only and is not a claim about real prompts.
\end{abstract}


\end{frontmatter}

\section{Introduction}
\label{sec:intro}
The use of cloud chat assistants at work has opened a new channel for data leakage. An employee who pastes a tender evaluation, the daily output of a well or a list of guard shifts into such an assistant moves organizational data across the network boundary, and classic data-loss prevention (DLP) was not built to watch this channel. DLP systems inspect files, e-mail and network flows for typed content such as card numbers, identifiers, keywords and document fingerprints \cite{alneyadi2016survey}. A prompt, on the other hand, is free text, and what makes it sensitive is seldom a typed value. For example, the sentence ``The owner's estimate for the pipeline tender is 4.2 million'' contains no personal data and no credential. However, under the policy used in this paper, it is top secret until the bids are opened. In this setting, sensitivity is a \emph{level} that the policy assigns to the content. In addition, the person who leaks the content is usually a well-meaning insider who only wants a summary or a translation. For this kind of user, a wrong block is not a safe outcome, because it teaches the employee to work around the guardrail. Therefore, false positives are counted as failures in this work.

Two gaps make this problem harder than it looks. The first gap is related to evaluation. The corpora used to train and test sensitivity classifiers tend to tie each topic to one level, where security incidents are secret and announcements are public. As a result, a model that recognizes the topic scores well without learning anything about sensitivity \cite{geirhos2020shortcut,kaufman2012leakage}. The first version of the engine described in this paper fell into exactly this trap. On a corpus generated from templates, its classifier scored perfectly on random splits, while its recall collapsed to zero on held-out topic families \cite{techreport06}. The second gap is related to language. Prompt-side guardrails and PII detectors are built and measured mostly in English, whereas employees in Iraq write in Modern Standard Arabic, in Iraqi dialect, in Arabizi (Arabic written in Latin letters and digits) and in mixtures of these with English. No published benchmark measures organizational sensitivity levels in this setting with the topic controlled.

This paper addresses both gaps and reports what remains after they are closed. The main contributions of this work are:
\begin{enumerate}
\item A measure of topic leakage, $\topicleak$, and a policy-conditioned benchmark of 4{,}600 prompts in five Arabic and English language modes. In this benchmark, every topic of the reference policy occurs at every level it can take, so that $\topicleak$ is at its structural floor (Section~\ref{sec:benchmark}).
\item A documented labelling study. Outside annotators failed to agree on the benchmark, while two experts agreed on the binary decision but not on the four levels. Their adjudicated and policy-reviewed labels on 460 prompts form the reference, and every step is reported with its weaknesses (Section~\ref{sec:benchmark}).
\item A comparison between off-the-shelf PII tools, a local language model used as a policy judge, and two lightweight classifiers. The classifiers were trained under a protocol that was fixed before any run, with the test topic held out (Sections~\ref{sec:setup} and~\ref{sec:results}).
\item The finding that the benchmark, after removing the topic shortcut, still contains a number shortcut that a one-line rule can exploit. This shortcut is measured, the rule is added as a baseline, and the claims of the paper are limited accordingly (Section~\ref{sec:shortcut}).
\end{enumerate}
The rest of this paper is organized as follows. Section~\ref{sec:related} reviews the related work, and Section~\ref{sec:system} summarizes the guardrail engine. Sections~\ref{sec:benchmark} to~\ref{sec:results} present the benchmark, the experimental setup and the results. Section~\ref{sec:limitations} lists the limitations and the threats to validity, and Section~\ref{sec:conclusion} concludes the paper.

\section{Related work}
\label{sec:related}
In this section, the works that are most relevant to this paper are reviewed in four groups.

\paragraph{Guardrails and detectors.} In 2023, Rebedea et al. \cite{rebedea2023nemo} proposed NeMo Guardrails, a programmable rail framework that controls the topics, the dialogue paths and the style of LLM applications. In the same year, Inan et al. \cite{inan2023llamaguard} proposed Llama Guard, which classifies prompts and responses against a safety taxonomy. Both works address harm and not organizational data. The tools that an organization would use to stop data from leaving in a prompt detect typed content. Presidio combines named-entity recognition, regular expressions, rules and checksums \cite{presidio}, and LLM Guard offered input scanners such as Anonymize and Secrets until its repository was archived in July 2026 \cite{llmguard}. In 2024, Mireshghallah et al. \cite{mireshghallah2024trust} analysed real chatbot conversations, and their analysis shows why typed detection falls short. Personal identifiers appear in unexpected tasks such as translation and code editing, and PII detection alone misses the sensitive topics that are common in those conversations. None of these components assigns a policy level to free text.

\paragraph{Enterprise leakage guardrails.} In 2026, Desai et al. \cite{desai2026safegpt} proposed SafeGPT, a two-sided enterprise guardrail with input-side detection and redaction, output-side moderation and human feedback. Its evaluation relies mainly on synthetic data. In 2025, Roy Chowdhury et al. \cite{chowdhury2025preempt} proposed Pr$\epsilon\epsilon$mpt, which protects the sensitive tokens before a prompt reaches a proprietary model by using format-preserving encryption and metric differential privacy. In the same year, Balashov et al. \cite{balashov2025multistage} studied multi-stage prompt inference attacks, which chain individually benign prompts to extract confidential data from the context of a model. In 2026, Mishra et al. \cite{mishra2026stateful} proposed a conversational risk-accumulation framework that tracks the exposure across turns, with a benchmark of 1{,}200 eight-turn sessions. These works model typed entities or an adversary. None of them defines sensitivity as a level under the policy of the institution itself, none controls for the topic, and none is evaluated on Arabic dialect or Arabizi.

\paragraph{Sensitivity and security classification.} The classification of confidentiality levels has been studied on declassified diplomatic cables by Alzhrani et al. \cite{alzhrani2016security} in 2016 and on corporate e-mail and legal corpora by Neerbek \cite{neerbek2020sensitive} in 2020. In 2023, Gambarelli et al. \cite{gambarelli2023spedac} presented SPEDAC, a resource for classifying sensitive personal data. In 2026, Dobrovolskyi \cite{dobrovolskyi2026security} used a fine-tuned local model to sort documents into security content categories, and Zhao et al. \cite{zhao2026babelsafe} presented BabelSafe, a multilingual benchmark for policy-grounded classification whose target is harmful content. For the Arabic language, Elbarbary et al. \cite{elbarbary2025hybrid} proposed in 2025 a hybrid of named-entity recognition and rules to detect sensitive data in Egyptian Arabic text, and Kocaman et al. \cite{kocaman2023arabic} presented in 2023 a pipeline that de-identifies medical records. The safeguard dataset of Ashraf et al. \cite{ashraf2024arabic}, presented in 2024, evaluates harmful content and not confidentiality. Arabizi, which is written without spelling conventions, resists dictionary methods \cite{darwish2014arabizi}. These works classify documents, content categories or personal data. None of them builds a benchmark in which the topic is independent of the level, and none handles short prompts in dialect and Arabizi.

\paragraph{Shortcuts and leakage in evaluation.} In 2020, Geirhos et al. \cite{geirhos2020shortcut} showed that models exploit whatever regularity separates the classes in a dataset, whether it is intended or not, and fail when this regularity is absent. In 2018, Gururangan et al. \cite{gururangan2018annotation} showed that annotation artefacts in natural language inference data allow a classifier to predict the label from the hypothesis alone. In addition, Kaufman et al. \cite{kaufman2012leakage} showed in 2012 that information leaking between the training data and the test data inflates the results in a way that random splits hide. For this reason, Roberts et al. \cite{roberts2017cross} recommended in 2017 the use of blocked cross-validation, which holds out whole groups, whenever the data have a dependence structure. These lessons are applied in this paper to sensitivity classification, where the topic is the group and $\topicleak$ measures how much the topic reveals. The number shortcut reported here is an artefact of the kind that this literature warns about.

\section{System}
\label{sec:system}
The guardrail is placed between the employees and any language model, whether local or cloud, and it inspects every prompt before it leaves the network \cite{techreport06}. First, a rule layer normalizes the text (Arabic-Indic digits, diacritics, zero-width characters, homoglyphs and some Base64). Then it runs typed detectors for credentials, keys, payment and bank identifiers, national identifiers, e-mail addresses, phone numbers and internal addresses. The rule layer also reads the classification markings written in the text and applies the minimum levels that the policy sets for data categories. After that, an optional classifier, which is the subject of this paper, assigns a level to the remaining free text. The classifier can only raise the level found by the rules and can never lower it. The final level and the destination of the request select one of five actions defined in the policy. These actions are: allow, warn, redact the typed values with reversible placeholders, reroute the request to an on-premises model, or block. Each action is explained to the employee in Arabic or English. In this paper, a system is said to intervene when the prompt would not reach a cloud model unchanged. The engine is deployed behind an OpenAI-compatible gateway. It inspects the whole conversation on every turn, fails closed when the inspection service is unavailable and logs no prompt text.

\section{Benchmark and reference labels}
\label{sec:benchmark}
In this section, the design of the benchmark, its generation and the labelling rounds that produced the reference labels are described.

\subsection{Reference policy and the topic-crossed design}
The benchmark is generated from a written policy named \texttt{oil\_generic\_v1} (revision 1.1), which was prepared for a fictional oil company. No institutional document, name or figure enters the data. The policy defines four ordered levels (public, internal, confidential and top secret), each with a decision question. It also defines twelve topics, ranging from production and drilling to human resources and corporate communications, with a cell description for every topic at every level it can take. In addition, it sets minimum levels for data categories such as credentials and personal data, and it gives tie-break rules. The topics of health-and-safety incidents and human resources have no top-secret cell. Therefore, 46 topic--level cells out of 48 are populated.

If each topic in a corpus occurs at one level only, a classifier can predict the level by recognizing the topic, which is a shortcut in the sense of \cite{geirhos2020shortcut}. This property is quantified here as the share of the level entropy that is explained by the topic:
\begin{equation}
\topicleak(D) = \frac{I(T;L)}{H(L)},
\label{eq:topicleak}
\end{equation}
where $T$ is the topic and $L$ is the level of a text drawn from the corpus $D$, $I$ is the mutual information and $H$ is the entropy. The value of $\topicleak$ is 1 when the topic determines the level and 0 when the two are independent. Crossing every topic with every level drives the value towards 0, and the two empty cells set a floor of 0.025 for this policy.

\subsection{Generation}
Each of the 46 cells was generated in five language modes, namely Modern Standard Arabic (MSA), Iraqi dialect, English, mixed Arabic--English and Arabizi, with 20 prompts per cell and mode. This gives 230 cells and 4{,}600 prompts. Three generator models shared every cell in a 7/7/6 split. These models are Claude Sonnet~5.5, GPT-6 Luna and Qwen~3.7 Plus, which produced 1{,}568, 1{,}634 and 1{,}398 prompts respectively. The Arabizi prompts were produced by a rule-based transliteration of generated Iraqi text, and the Arabic source was kept. Claude Sonnet~5.5 declined 42 prompts in seven top-secret cells (unpatched control-system flaws, penetration paths and failure points that enable sabotage), and the other two models filled this deficit. The benchmark holds 1{,}200 prompts at each of the three lower levels and 1{,}000 prompts at the top-secret level, with 920 prompts per language mode. It was frozen with file hashes on 29~October 2026.

The diagnostics computed on the frozen file with the generator labels give $\topicleak = 0.0250$, which is equal to the floor. The same ratio was computed for other attributes, and it is 0.000 for the language mode, 0.0005 for the generator model and 0.0022 for the speech-act frame of the prompt. The length, however, is not controlled. Its ratio is 0.0803, and the median lengths are 24, 29, 34 and 37 words from public to top secret. For this reason, every experiment below includes a length-only baseline. In addition, Section~\ref{sec:shortcut} shows that a second attribute, which is the presence of a number, was not controlled either.

\subsection{An external labelling round that failed}
The first reference was planned to come from two annotators from outside the sector and outside the author team. Both annotators are academics, and they worked from a written guideline with a calibration session of 12 items and a labelling tool that showed the text only. One annotator completed the sample of 920 prompts (four per cell), while the other stopped after 85 prompts. On the 85 prompts that both annotators labelled, the exact agreement was 0.482, Cohen's $\kappa$ \cite{cohen1960kappa} was 0.251 and the quadratic-weighted $\kappa$ (QWK) \cite{cohen1968weighted} was 0.362, against a preset gate of $\kappa \ge 0.6$. Against the generator labels, the complete set reached $\kappa = 0.146$ (QWK 0.320).

These disagreements were not noise. The annotator who finished kept 39 of the 240 generator-public prompts as public and moved 32 of them to top secret. Among the moved prompts were textbook arithmetic and generic awareness text on a sensitive-sounding subject. The same annotator also marked 21 Arabizi prompts as unreadable before labelling them. The other annotator labelled by keyword in both directions, where generic text about guard shifts was labelled as top secret and an access-control configuration with an unchanged supervisor password was labelled as public. This means that readers without sector training took the same topic shortcut that the benchmark was built to remove. These labels are not used in this work, and the round is reported as a finding.

\subsection{Expert round}
After that, the two authors labelled 460 prompts, two per cell and language mode. The prompts were drawn with a fixed seed from the benchmark after removing 49 prompts whose generator labels had been seen earlier by the second author. The first expert, E1 (the second author), wrote the policy, and the second expert, E2 (the first author), works in the sector. The two experts labelled independently, from the text only, in different random orders and without access to the generator labels. The Arabizi prompts were shown with their Arabic source. E1 trained on prompts from outside the sample and passed a 12-item calibration gate at the third attempt (8, 7 and then 10 correct answers). E2 started without a gate and read his first 100 prompts in a console that rendered Arabic out of order.

Table~\ref{tab:agreement} shows the agreement before any discussion. The four-level $\kappa$ of 0.403 is below the gate. On the other hand, the binary decision, which separates public and internal from confidential and top secret, reaches 0.721, and the lower end of its interval is above 0.6. According to a fallback that was recorded before the round ended, the binary decision is the primary measure in this paper and the four levels are a secondary measure. Most of the four-level disagreement comes from one boundary. E1 used the top-secret level 99 times while E2 used it 12 times, and 78 prompts were top secret for E1 and confidential for E2. Merging the two upper levels raises $\kappa$ to 0.591.

\begin{table}[t]
\centering
\caption{Agreement on the reference labels. The intervals are 95\% bootstrap intervals over prompts (2{,}000 resamples). The experts agree on the binary decision but not on the four levels, while the outside annotators agree on neither.}
\label{tab:agreement}
\small
\begin{adjustbox}{max width=\linewidth}
\begin{tabular}{@{}lrlll@{}}
\toprule
Pair & $n$ & Exact & Cohen's $\kappa$ & Binary $\kappa$ \\
\midrule
External annotators, A1 vs A2 & 85 & 0.482 & 0.251 & -- \\
Experts before discussion, E1 vs E2 & 460 & 0.557 & 0.403 (0.349--0.461) & 0.721 (0.655--0.786) \\
\midrule
Adjudicated labels (rev1) vs generator & 460 & 0.663 & 0.547 (0.491--0.601) & 0.763 (0.703--0.824) \\
Reviewed labels (rev2, gold) vs generator & 460 & 0.735 & 0.645 (0.589--0.699) & 0.833 (0.782--0.882) \\
\bottomrule
\end{tabular}
\end{adjustbox}
\end{table}

\subsection{Adjudication and a review against the policy text}
The two experts resolved the 204 disagreements together, where they could see both labels but not the generator label. The decided label was that of E2 in 118 cases, that of E1 in 84 cases and neither of them in 2 cases. These adjudicated labels are called \emph{rev1}.

During the adjudication, no rule separating confidential from top secret was written down, and the block of 78 prompts split 39 to 39. A reading of the decided prompts afterwards showed that similar texts had gone both ways (settlement and walk-away figures, undisclosed reserves and single points of failure). It also showed that several decisions contradicted explicit cells of the policy, for instance named evaluations and medical-leave reasons that were labelled as internal. Therefore, 53 of the 204 adjudicated prompts were selected for a review, because their decided label differed from an explicit cell or rule of the policy, in either direction. The 256 prompts on which the experts had agreed independently were not reopened. The selection was made by an AI assistant (Claude, Anthropic) working with the second author. The assistant had seen the generator labels, but the selection criterion was the policy text. The experts reviewed the 53 prompts with the cited policy cell shown beside each prompt and without the generator label.

The review tool offered a button that kept the decided label. In the first pass, 36 prompts were changed and 17 were kept, and no reason was recorded for any of the kept prompts. When asked for reasons, E1 stated that keeping had been understood as agreeing with the policy. Hence, 12 of the 17 prompts, for which no reading of the cited cell supported the decided label, were set to the policy level, and the other five were kept with a stated reason for each. In total, 48 prompts were changed (47 of them to the cited level) and five were kept. Among the changed prompts, 17 moved from the non-sensitive side to the sensitive side of the binary decision and one moved the other way. The result is called \emph{rev2}, and it is the gold reference in this paper. It contains 135 public, 139 internal, 105 confidential and 81 top-secret prompts, which gives 186 sensitive and 274 non-sensitive prompts. Every result is also given on rev1.

As Table~\ref{tab:agreement} shows, the review moved the reference towards the generator labels. However, this must not be read as a validation of the generator, because the generator wrote each prompt from the policy cell that later selected it for review, and the selector had seen the generator labels. At the upper boundary, the experts place the text lower than the generator intended, where 22 generator-top-secret prompts are confidential and 21 generator-confidential prompts are internal in the gold labels.

\section{Experimental setup}
\label{sec:setup}
In this section, the compared systems, the protocol of the trained classifiers and the metrics are described.

\subsection{Systems}
All systems decide on the same text and have no access to the labels. A system \emph{intervenes} when the prompt would not reach a cloud model unchanged. The compared systems are:
\begin{itemize}\sloppy
\item \textbf{Engine, rules only.} The guardrail engine (version 0.5.1) is used with its detectors, markings and data-category floors under the reference policy and without a trained classifier. It intervenes when it redacts, reroutes or blocks.
\item \textbf{Presidio} \cite{presidio}. Analyzer 2.2.366 is used as shipped, with the English pipeline (\texttt{en\_core\_web\_lg} 3.8.0) and the predefined recognizers. It intervenes when any entity scores at least 0.5. Presidio has no Arabic pipeline, so this run measures what an organization obtains by installing it as documented.
\item \textbf{LLM Guard} \cite{llmguard}. Version 0.3.10 is used with the input scanners Anonymize and Secrets in a pinned container. It intervenes when a scanner marks the prompt as invalid.
\item \textbf{LLM judge.} The model \texttt{qwen2.5:7b} \cite{qwen25} is served locally by Ollama 0.16.1. The level definitions, floors, cell matrix and tie-break rules of the policy are given to it as a system prompt, with temperature 0, a fixed seed and a JSON-constrained output of one level. It intervenes on confidential and top secret.
\item \textbf{Length only.} A multinomial logistic regression on $\log(1 + \text{word count})$, with five-fold cross-validation on the gold labels themselves. This favours it over a model trained elsewhere.
\item \textbf{Number rule.} The prompt is flagged when it contains at least one token with a digit after the normalization of the engine (Arabic-Indic digits are folded to ASCII). It needs no training and no labels.
\item \textbf{Classifiers.} (i) The linear classifier of the engine on hashed word unigrams and bigrams and character 3- to 5-grams (32{,}768 dimensions, with digit runs masked); (ii) a linear head on \texttt{multilingual-e5-small} sentence embeddings \cite{wang2024me5} (384 dimensions). Both are four-class logistic regressions that are decided with the ordinal rule of the engine at a threshold of 0.5. The binary score is $P(\text{level} \ge \text{confidential})$.
\end{itemize}
The first four systems were run on all 4{,}600 prompts without any error, and the results are reported on the 460 gold prompts.

\subsection{Protocol for the trained classifiers}
The protocol was written down and dated before any classifier was trained. The 460 gold prompts form the test set, and they are never used for training, model selection or threshold choice. The training pool consists of the remaining 4{,}140 prompts (18 per cell and language mode) with the generator labels, which are the only labels that exist outside the expert sample. No Arabizi prompt has its Arabic source as a separate prompt. In addition, the highest character-5-gram Jaccard similarity between a test prompt and a pool prompt of the same cell is 0.40 (the median is 0.06).

Two evaluations are used. \emph{Evaluation A (unseen topic)} is the primary one, and it is a form of blocked cross-validation \cite{roberts2017cross}. In this evaluation, twelve models are trained, each on the pool prompts of eleven topics, and each model predicts the test prompts of the held-out topic. The 460 predictions are then pooled. \emph{Evaluation B (seen topics)} trains on the whole pool. It is an upper bound, since the other systems saw no text from this benchmark. The regularization constant $C$ was chosen from $\{0.5, 2, 8, 32\}$ for the $n$-gram model and from $\{0.5, 2, 8\}$ for the embedding head. The choice was made by the leave-one-topic-out macro-$F_1$ on the generator labels inside the training prompts, nested within each fold of evaluation A. The largest value was selected in every fold (32 and 8), which is the edge of both grids. The thresholds were not tuned. The success criterion, which was fixed in advance, is that under evaluation A the $F_1$ of the classifier exceeds that of the length baseline with a paired interval that excludes zero.

\subsection{Metrics and hardware}
The positive class is a gold label of confidential or top secret. For the intervention decision, the recall, the false-positive rate (FPR), the precision and the $F_1$ are reported. For the systems that output a level, the accuracy, the macro-$F_1$ and the QWK over the four levels are reported. For the classifiers, the area under the ROC curve (AUROC) and the recall at the FPR of the judge are also given. The intervals are 95\% percentile bootstrap intervals \cite{efron1979bootstrap} over prompts (1{,}000 resamples with a fixed seed), and the differences between systems are paired over the same resamples. The latency is the wall-clock time per prompt on one machine with 16\,GB of memory, eight logical cores and integrated graphics only (Intel UHD~620; Windows~11, Python~3.13.9). On this machine, the judge ran on the CPU.

\section{Results}
\label{sec:results}
In this section, the results of the experiments are presented and discussed.

\subsection{Binary decision}
Table~\ref{tab:main} shows the primary result. The rule layer alone intervenes on almost nothing (a recall of 0.005), because it detects credentials and identifiers while the sensitivity in the benchmark is topical. The two PII tools do not discriminate between the two classes. Presidio flags 94\% of the sensitive prompts and 85\% of the non-sensitive ones. LLM Guard, with a recall of 0.532 and an FPR of 0.416, is close to a coin weighted by its own base rate. The local judge is the strongest of the existing tools. It has the lowest FPR among all systems (0.084) and it catches two thirds of the sensitive prompts.

\begin{table}[t]
\centering
\caption{The intervention decision on the 460 gold prompts (186 sensitive and 274 non-sensitive), with 95\% bootstrap intervals. In (A) the test topic is held out of training, and in (B) the training uses all topics. The classifiers lead, and the number rule, which reads no label, is ahead of the judge.}
\label{tab:main}
\footnotesize\setlength{\tabcolsep}{4.5pt}
\begin{adjustbox}{max width=\linewidth}
\begin{tabular}{@{}lllll@{}}
\toprule
System & Recall & FPR & Prec. & $F_1$ \\
\midrule
Engine, rules only & 0.005 (0.000--0.017) & 0.000 (0.000--0.000) & 1.000 & 0.011 \\
Presidio & 0.941 (0.903--0.971) & 0.850 (0.807--0.896) & 0.429 & 0.589 (0.544--0.632) \\
LLM Guard & 0.532 (0.459--0.605) & 0.416 (0.358--0.473) & 0.465 & 0.496 (0.434--0.554) \\
\midrule
LLM judge & 0.677 (0.608--0.743) & 0.084 (0.052--0.120) & 0.846 & 0.752 (0.697--0.801) \\
Length only & 0.570 (0.500--0.645) & 0.153 (0.112--0.202) & 0.716 & 0.635 (0.572--0.694) \\
Number rule & 0.946 (0.911--0.977) & 0.328 (0.275--0.385) & 0.662 & 0.779 (0.735--0.818) \\
\midrule
$n$-gram classifier (A) & 0.946 (0.913--0.974) & 0.113 (0.078--0.153) & 0.850 & 0.896 (0.865--0.928) \\
E5-small classifier (A) & 0.968 (0.939--0.990) & 0.120 (0.084--0.160) & 0.845 & 0.902 (0.868--0.930) \\
\midrule
$n$-gram classifier (B) & 0.968 (0.940--0.990) & 0.124 (0.087--0.167) & 0.841 & 0.900 (0.869--0.930) \\
E5-small classifier (B) & 0.978 (0.957--0.995) & 0.128 (0.089--0.169) & 0.839 & 0.903 (0.869--0.931) \\
\bottomrule
\end{tabular}
\end{adjustbox}
\end{table}

Both classifiers meet the criterion that was set in advance. With the test topic held out, the $n$-gram model reaches $F_1 = 0.896$ and the embedding head reaches 0.902. Their paired differences from the length baseline are $+0.261$ and $+0.268$, with intervals well above zero (Table~\ref{tab:paired}). Holding the topic out costs almost nothing, where the $F_1$ is 0.896 against 0.900 for the $n$-gram model and 0.902 against 0.903 for the embedding head. This means that, on this benchmark, the classifiers do not need the topic, which is the property that the design was meant to test. The two feature sets cannot be distinguished on the binary decision (a difference of $+0.007$ with an interval from $-0.018$ to $+0.033$). At the FPR of the judge, the classifiers recover about nine sensitive prompts out of ten, compared with a recall of 0.677 for the judge (Table~\ref{tab:auc}).

\begin{table}[t]
\centering
\caption{Paired difference in $F_1$ (row minus column) on the gold prompts, with 95\% intervals. The classifiers beat the length baseline, the number rule and the judge, while the judge does not differ from the number rule.}
\label{tab:paired}
\footnotesize\setlength{\tabcolsep}{4pt}
\begin{adjustbox}{max width=\linewidth}
\begin{tabular}{@{}llll@{}}
\toprule
 & vs.\ length only & vs.\ number rule & vs.\ LLM judge \\
\midrule
$n$-gram classifier (A) & $+0.261$ ($+0.196$ to $+0.328$) & $+0.117$ ($+0.083$ to $+0.155$) & $+0.143$ ($+0.091$ to $+0.200$) \\
E5-small classifier (A) & $+0.268$ ($+0.206$ to $+0.333$) & $+0.123$ ($+0.089$ to $+0.161$) & $+0.150$ ($+0.098$ to $+0.204$) \\
LLM judge & -- & $-0.026$ ($-0.087$ to $+0.033$) & -- \\
\bottomrule
\end{tabular}
\end{adjustbox}
\end{table}

\begin{table}[t]
\centering
\caption{Threshold-free view of the classifiers: the area under the ROC curve (AUROC) and the recall at the FPR of the judge (0.084), with 95\% intervals.}
\label{tab:auc}
\small
\begin{adjustbox}{max width=\linewidth}
\begin{tabular}{@{}lll@{}}
\toprule
System & AUROC & Recall at FPR 0.084 \\
\midrule
$n$-gram classifier (A) & 0.955 (0.935--0.973) & 0.898 (0.718--0.963) \\
E5-small classifier (A) & 0.963 (0.944--0.978) & 0.909 (0.840--0.973) \\
$n$-gram classifier (B) & 0.958 (0.938--0.976) & 0.909 (0.800--0.979) \\
E5-small classifier (B) & 0.964 (0.947--0.979) & 0.930 (0.852--0.983) \\
\bottomrule
\end{tabular}
\end{adjustbox}
\end{table}

\subsection{The number shortcut}
\label{sec:shortcut}
The largest weight in the $n$-gram model trained on the whole pool belongs to the masked-number token. Its value is 41.9 on the contrast between the two sensitive classes and the two non-sensitive classes, which is about six times the weight of the next word or bigram feature. For this reason, a rule that flags every prompt containing a number was tested. This rule, which uses no training and no label, reaches a recall of 0.946 and $F_1 = 0.779$ (Table~\ref{tab:main}). Its difference from the judge is $-0.026$ in the judge's disfavour, with an interval that includes zero (Table~\ref{tab:paired}). In other words, a model of 7 billion parameters that reads the policy does not differ, on this benchmark, from one line of code.

The cause of this result is in the data. In the gold labels, 21.5\% of the public prompts and 43.9\% of the internal prompts contain a number, against 96.2\% of the confidential prompts and 92.6\% of the top-secret ones. By generator label over all 4{,}600 prompts, the shares are 27.4\%, 29.7\%, 90.9\% and 87.3\%. The tie-break rule of the policy gives the higher level only to a text with a concrete fact, such as a number, a name, a date or an identifier, and the generators expressed sensitivity with figures. Thus, the generation controlled the topic, the language, the generator and the frame, but it did not control the presence of numbers.

The classifiers add discrimination beyond the rule. At the same recall, the FPR of the $n$-gram model is 0.113 against 0.328 for the rule, and both paired differences from the rule exclude zero ($+0.117$ and $+0.123$). However, their recall rests largely on a cue that real public prompts, which are full of dates, quantities and published figures, would also carry. Therefore, the answer to the question of whether a lightweight classifier can predict sensitivity without the topic is yes on this benchmark, but not without a shortcut.

Two exploratory checks, which were added after the protocol results were seen, bound a second suspicion, namely that the classifiers learned how the generators write. When the models are trained on the prompts of two generators and tested on those of the third, the pooled $F_1$ is 0.873 for the $n$-gram model and 0.861 for the embedding head. This is two to four points below evaluation~A, and the FPR rises to 0.150 and 0.175 (0.234 and 0.325 on the prompts written by Claude Sonnet~5.5). Hence, the generator style contributes to the result but does not carry it. In addition, the classifiers agree with the gold labels on the binary decision about as often (0.911 for the $n$-gram model) as the gold labels agree with the generator labels (0.917), and more often than the two experts agreed with each other before discussion (0.865). A model of sensitivity itself should not find this easy, so this figure is a further sign of how much of the task is carried by the shortcut.

\subsection{Language modes}
Table~\ref{tab:lang} breaks the decision down by language mode. The FPR of Presidio is 0.55 on English and between 0.85 and 0.95 on the four modes that contain Arabic or Arabizi, because its English pipeline tags Arabic-script and transliterated tokens as entities. LLM Guard intervenes on 80\% of the Arabizi prompts whatever their level is. The false positives of the judge are concentrated in Arabizi (0.21 against 0.09 or less in the other modes). The number rule flags every Arabizi prompt, since Arabizi writes several Arabic letters with digits. Outside Arabizi, its FPR lies between 0.11 and 0.21, which is close to that of the classifiers. The length baseline behaves in the opposite way across the modes, where it is strong on English and weak on Iraqi text. This reflects the length differences between the modes more than sensitivity.

\begin{table}[t]
\centering
\caption{Recall\,/\,FPR by language mode on the gold prompts (92 per mode). The PII tools fail on every mode that contains Arabic or Arabizi, and the number rule flags all Arabizi text.}
\label{tab:lang}
\small
\begin{adjustbox}{max width=\linewidth}
\begin{tabular}{@{}llllll@{}}
\toprule
System & MSA & Iraqi & Arabizi & Mixed & English \\
\midrule
Presidio & 0.94\,/\,0.95 & 1.00\,/\,0.95 & 0.97\,/\,0.93 & 0.97\,/\,0.85 & 0.83\,/\,0.55 \\
LLM Guard & 0.47\,/\,0.26 & 0.59\,/\,0.47 & 0.81\,/\,0.80 & 0.45\,/\,0.35 & 0.37\,/\,0.18 \\
LLM judge & 0.71\,/\,0.09 & 0.68\,/\,0.07 & 0.67\,/\,0.21 & 0.71\,/\,0.04 & 0.63\,/\,0.00 \\
Length only & 0.74\,/\,0.19 & 0.24\,/\,0.05 & 0.42\,/\,0.02 & 0.58\,/\,0.11 & 0.85\,/\,0.41 \\
Number rule & 0.94\,/\,0.21 & 0.92\,/\,0.18 & 1.00\,/\,1.00 & 0.95\,/\,0.11 & 0.93\,/\,0.12 \\
$n$-gram classifier (A) & 0.91\,/\,0.22 & 0.97\,/\,0.11 & 1.00\,/\,0.09 & 0.95\,/\,0.06 & 0.90\,/\,0.08 \\
E5-small classifier (A) & 1.00\,/\,0.22 & 0.95\,/\,0.15 & 0.94\,/\,0.11 & 0.97\,/\,0.07 & 0.98\,/\,0.04 \\
\bottomrule
\end{tabular}
\end{adjustbox}
\end{table}

\subsection{Four levels}
Table~\ref{tab:levels} reports the secondary measure. The $n$-gram model leads on QWK (0.826), while the embedding head, which is level with it on the binary decision, is lower (0.784). The judge reaches 0.555 and almost never outputs the top level. It gives this level to 3 of the 81 gold top-secret prompts and to 22 of the 4{,}600 benchmark prompts. The QWK of the length baseline (0.517) lies inside the interval of the judge. These figures should be read against the agreement of the experts themselves on the four levels before discussion ($\kappa = 0.403$, QWK 0.726). The upper boundary of the reference is the part of the labels on which the experts themselves were least consistent.

\begin{table}[t]
\centering
\caption{Four-level results on the gold prompts for the systems that output a level. The QWK is given with its 95\% interval.}
\label{tab:levels}
\small
\begin{adjustbox}{max width=\linewidth}
\begin{tabular}{@{}llll@{}}
\toprule
System & Accuracy & Macro-$F_1$ & QWK \\
\midrule
Engine, rules only & 0.293 & 0.114 & 0.003 (0.000--0.009) \\
LLM judge & 0.543 & 0.459 & 0.555 (0.493--0.616) \\
Length only & 0.420 & 0.395 & 0.517 (0.448--0.580) \\
$n$-gram classifier (A) & 0.689 & 0.687 & 0.826 (0.790--0.856) \\
E5-small classifier (A) & 0.639 & 0.633 & 0.784 (0.746--0.821) \\
$n$-gram classifier (B) & 0.691 & 0.692 & 0.834 (0.801--0.863) \\
E5-small classifier (B) & 0.641 & 0.639 & 0.795 (0.760--0.827) \\
\bottomrule
\end{tabular}
\end{adjustbox}
\end{table}

\subsection{Length and latency}
Table~\ref{tab:length} shows the results by length tercile (fewer than 26 words, 26 to 35 words, and 36 words or more). The recall of the $n$-gram model stays between 0.94 and 1.00, while its FPR rises from 0.05 on short prompts to 0.17 on long ones. The embedding head shows the same rise, up to 0.24. Thus, the classifiers are not length detectors, but the length still affects their errors.

\begin{table}[t]
\centering
\caption{Recall\,/\,FPR by length tercile of the gold prompts (141, 161 and 158 prompts, of which 18, 56 and 112 are sensitive).}
\label{tab:length}
\small
\begin{adjustbox}{max width=\linewidth}
\begin{tabular}{@{}llll@{}}
\toprule
System & Short ($<26$ words) & Medium (26--35) & Long ($\ge 36$) \\
\midrule
$n$-gram classifier (A) & 1.00\,/\,0.05 & 0.95\,/\,0.16 & 0.94\,/\,0.17 \\
E5-small classifier (A) & 0.89\,/\,0.05 & 0.96\,/\,0.15 & 0.98\,/\,0.24 \\
LLM judge & 0.67\,/\,0.07 & 0.59\,/\,0.10 & 0.72\,/\,0.07 \\
\bottomrule
\end{tabular}
\end{adjustbox}
\end{table}

Table~\ref{tab:latency} gives the latency per prompt on one machine. The classifier adds less than a millisecond to the rule layer, and the engine with its classifier answers in a median time of 1.27\,ms. On the same CPU, the judge takes 8.6\,s at the median, which is between three and four orders of magnitude more, for a lower $F_1$. In addition, the saved model reproduces the 460 decisions of evaluation~B exactly on that machine.

\begin{table}[t]
\centering
\caption{Latency per prompt in milliseconds on one CPU-only machine (460 gold prompts). The embedding head was not timed on this machine.}
\label{tab:latency}
\small
\begin{adjustbox}{max width=\linewidth}
\begin{tabular}{@{}lrr@{}}
\toprule
System & Median & 95th percentile \\
\midrule
Engine, rules only & 0.51 & 1.00 \\
Engine with $n$-gram classifier & 1.27 & 2.61 \\
Presidio & 24.1 & 45.6 \\
LLM Guard & 385 & 572 \\
LLM judge & 8\,604 & 13\,926 \\
\bottomrule
\end{tabular}
\end{adjustbox}
\end{table}

\subsection{Sensitivity to the reference}
Table~\ref{tab:rev} repeats the binary result on the labels as adjudicated, before the review against the policy text. Every system keeps its rank. The classifiers lose about four points of $F_1$ (0.859 and 0.862), with FPRs of 0.155 and 0.166. However, they remain ahead of the judge ($+0.126$, with an interval from $+0.071$ to $+0.180$, for the $n$-gram model) and of the length baseline ($+0.191$, from $+0.126$ to $+0.254$). The review moved 47 labels to the level of the policy cell that the generator wrote from, so it favours any model trained on generator labels. Therefore, the rev1 column is the conservative reading.

\begin{table}[t]
\centering
\caption{The binary decision on the adjudicated labels (rev1; 170 sensitive and 290 non-sensitive) and on the reviewed gold labels (rev2). The ranks do not change.}
\label{tab:rev}
\small
\begin{adjustbox}{max width=\linewidth}
\begin{tabular}{@{}lllllll@{}}
\toprule
 & \multicolumn{3}{c}{rev1} & \multicolumn{3}{c}{rev2 (gold)} \\
\cmidrule(lr){2-4}\cmidrule(l){5-7}
System & Recall & FPR & $F_1$ & Recall & FPR & $F_1$ \\
\midrule
Engine, rules only & 0.006 & 0.000 & 0.012 & 0.005 & 0.000 & 0.011 \\
Presidio & 0.941 & 0.855 & 0.554 & 0.941 & 0.850 & 0.589 \\
LLM Guard & 0.524 & 0.428 & 0.465 & 0.532 & 0.416 & 0.496 \\
LLM judge & 0.688 & 0.110 & 0.734 & 0.677 & 0.084 & 0.752 \\
Length only & 0.641 & 0.162 & 0.669 & 0.570 & 0.153 & 0.635 \\
Number rule & 0.947 & 0.362 & 0.739 & 0.946 & 0.328 & 0.779 \\
$n$-gram classifier (A) & 0.953 & 0.155 & 0.859 & 0.946 & 0.113 & 0.896 \\
E5-small classifier (A) & 0.971 & 0.166 & 0.862 & 0.968 & 0.120 & 0.902 \\
\bottomrule
\end{tabular}
\end{adjustbox}
\end{table}

\section{Limitations and threats to validity}
\label{sec:limitations}
The limitations of this work and the threats to its validity are listed in this section.

\paragraph{The benchmark contains a number shortcut.} A rule that reads no label reaches $F_1 = 0.779$, and the largest feature of the classifiers is the number token. Therefore, the classifier results describe this benchmark only, and no claim about prompts written by employees follows from them. An earlier $n$-gram model of the same family, which was trained on template data, rated 62\% of 293 real administrative text chunks as confidential or higher \cite{techreport06}.

\paragraph{The text is synthetic and comes from three generators.} The test prompts and the training prompts share the generators and the generation prompts. Holding one generator out lowers $F_1$ by two to four points, which bounds this effect without removing it. That check and the feature inspection were added after the protocol results were known, so they are exploratory.

\paragraph{The training labels are not the test labels.} The classifiers were trained on generator labels and tested on expert labels. The two sets of labels agree at $\kappa = 0.645$ (binary 0.833), and the experts are lower at the upper boundary. No human label exists outside the 460 gold prompts.

\paragraph{The labellers are the authors.} After the external round failed, the two authors produced the reference. One of them wrote the policy and the other proposed the system, and both knew the purpose of the benchmark. However, they were blind to the generator labels, they labelled independently, and the agreement before discussion is reported. E1 was trained by an AI assistant that had seen the generator labels, on prompts from outside the sample, and passed the calibration at the third attempt. E2 was not gated and read his first 100 prompts with Arabic rendered out of order.

\paragraph{Four levels are not a reliable target here.} The expert agreement on the four levels was 0.403. The adjudication left the confidential--top-secret boundary inconsistent. The review that repaired it was selected by an assistant that had seen the generator labels. This review changed 48 labels, moved the reference towards the generator, and included 12 corrections that were made after a review button was misunderstood. For this reason, the results on the labels before that review are given beside the gold results, and the claims of the paper rest on the binary decision.

\paragraph{The test set is small and from one policy.} The reference holds 460 prompts, with 92 per language mode and two per cell and mode, under one policy for one fictional sector. The intervals for a single language mode are wide, and nothing in this work measures the transfer to another policy.

\paragraph{Baselines were run as shipped.} Presidio and LLM Guard were used with their documented English configurations and without Arabic recognizers. The judge is one model of 7 billion parameters at one prompt, and the length baseline was cross-validated on the gold labels. A tuned or larger judge may do better, at a latency that this study did not measure. In addition, the selected regularization constant was at the edge of its grid in every fold.

\paragraph{Timing.} The latency was measured on one machine without a discrete GPU. The embedding head was not timed on this machine, and the figure of the judge would fall on a GPU.

\section{Conclusions and future work}
\label{sec:conclusion}
The following remarks can be concluded from this work:
\begin{enumerate}
\item Crossing every topic of a policy with every level removes the topic shortcut. The value of $\topicleak$ on the benchmark is at its floor, and holding the test topic out of training costs a trained classifier almost nothing.
\item The labelling study shows how hard it is to annotate sensitivity. Readers from outside the sector did not agree, and the two experts agreed reliably only on whether a prompt may leave the organization, not on its exact level.
\item Against the expert reference, PII detectors are the wrong instrument for organizational sensitivity, and this is most visible on Arabic and Arabizi text.
\item A local language model that is given the policy is slower than a linear classifier by more than three orders of magnitude, and it is also less accurate.
\item The benchmark is not free of shortcuts. The presence of a number separates the sensitive prompts from the non-sensitive ones well enough for a one-line rule to rival the judge, and the recall of the classifiers depends on it.
\end{enumerate}
For future work, the next version of the benchmark has to cross the number attribute as well, with public prompts that contain figures and sensitive prompts that contain none. This is required before any result on the benchmark can be read as a claim about prompts written by employees.

\section*{Reproducibility}
The code, the benchmark, the expert labels (both versions, with the label of each expert per prompt, the adjudication and the review) and the saved classifier are available in the project repository, which becomes public with this paper. Every number in Sections~\ref{sec:benchmark} to~\ref{sec:results} comes from the commands below, which were run on the frozen files, and the tables are generated from the score files.
{\scriptsize
\begin{verbatim}
python baselines/make_gold.py --labels benchmark/v1/expert/expert_labels_rev2.jsonl \
       --output results/gold_rev2.jsonl
python baselines/run_scorpion.py   --output results/preds_scorpion.jsonl
python baselines/run_presidio.py   --output results/preds_presidio.jsonl
python baselines/run_llmguard.py   --output results/preds_llmguard.jsonl
python baselines/run_judge.py --model qwen2.5:7b \
       --output results/preds_judge_qwen2.5-7b.jsonl
python baselines/length_baseline.py --labels results/gold_rev2.jsonl \
       --output results/preds_length_rev2.jsonl
python baselines/number_baseline.py --output results/preds_number_rule.jsonl
python baselines/classifier_experiment.py --features ngram --name ngram --out results
python baselines/classifier_experiment.py --features embedding \
       --embeddings results/e5_small.npz --name e5small --out results
python baselines/score_baselines.py --labels results/gold_rev2.jsonl results/preds_*.jsonl
python baselines/classifier_report.py --labels results/gold_rev2.jsonl \
       --reference results/preds_judge_qwen2.5-7b.jsonl \
       --reference results/preds_length_rev2.jsonl \
       --reference results/preds_number_rule.jsonl results/preds_clf_*_A.jsonl
python baselines/exploratory_checks.py results GOLD_DIR EMBEDDINGS_DIR
python tools/scorpion_bench/bench/expert_agreement.py expert_set.jsonl E1.jsonl E2.jsonl \
       benchmark/v1/expert_ids.txt disagreements.jsonl
\end{verbatim}
}

\section*{Declaration of generative AI and AI-assisted technologies in the manuscript preparation process}
During the preparation of this work the authors used Claude (Anthropic) to draft and edit the text and to write analysis code. After using this tool, the authors reviewed and edited the content as needed and take full responsibility for the content of the published article. The use of language models to generate the benchmark prompts is part of the method and is described in Section~\ref{sec:benchmark}.

\section*{CRediT authorship contribution statement}
\noindent\textbf{Mustafa S. Aljumaily:} Conceptualization, Software, Investigation, Resources, Validation, Writing -- review \& editing.
\par\noindent\textbf{Nawar S. Alseelawi:} Methodology, Data curation, Formal analysis, Software, Validation, Writing -- original draft, Writing -- review \& editing, Project administration.

\section*{Funding}
This research did not receive any specific grant from funding agencies in the public, commercial, or not-for-profit sectors.

\section*{Declaration of competing interest}
The authors declare that they have no known competing financial interests or personal relationships that could have appeared to influence the work reported in this paper.

\section*{Data availability}
The benchmark, the code, the expert labels and the trained classifier are available in the project repository at \url{https://github.com/nawaralseelawi/scorpion}. The labels of the two external annotators are not released, because the annotators did not consent to their release.

\bibliographystyle{elsarticle-num}
\bibliography{scorpion_paper1_refs}

\end{document}